\documentclass[numsec,webpdf,modern,medium,namedate]{oup-authoring-template}

\onecolumn

\graphicspath{{Fig/}}
\newcommand{\societylogo}{}

\theoremstyle{thmstyleone}

\theoremstyle{thmstyletwo}

\newtheorem{remark}{Remark}

\theoremstyle{thmstylethree}

\usepackage{booktabs}
\usepackage{rotating}

\renewcommand{\figalttext}[2][]{%
    \par\smallskip
    \noindent
    \begin{minipage}{\linewidth}
        \footnotesize
        \raggedright
        \textbf{Alt text:} #2
    \end{minipage}
    \par
}

\makeatletter
\def\ps@preprint{%
  \def\@oddhead{\hfill\normalfont\thepage}%
  \def\@evenhead{\normalfont\thepage\hfill}%
  \let\@oddfoot\@empty
  \let\@evenfoot\@empty
}
\let\ps@opening\ps@preprint
\makeatother

\begin{document}
\pagestyle{preprint}


\title[RR-FPCA modelling]{
Reduced-Rank Functional Modelling of Zero-Inflated
and Overdispersed Longitudinal Count Covariates
for Time-Varying Association Analysis in Microbiome Research}

\author[1]{Yuyao Wang}
\author[1,$\ast$]{Mixia Wu}

\address[1]{
    \orgdiv{School of Mathematics, Statistics and Mechanics},
    \orgname{Beijing University of Technology},
    \orgaddress{
        \street{Pingleyuan 100},
        \postcode{100124},
        \state{Beijing},
        \country{China}
    }
}

\corresp[$\ast$]{
    Corresponding author.
    \href{mailto:wumixia@bjut.edu.cn}{wumixia@bjut.edu.cn}
    
}


\abstract{
Characterising associations between longitudinal microbial abundances and health outcomes is crucial for understanding host--microbiome interactions. However, microbial count data often exhibit excess zeros, overdispersion, and within-subject dependence. Sparse and irregular observations further complicate statistical modelling and inference.
We propose a reduced-rank functional principal component analysis approach for modelling longitudinal count data within a two-stage framework for time-varying association analysis. By embedding a low-rank functional representation in the positive-count component of a hurdle negative binomial model, the approach accommodates complex count distributions and within-subject dependence, facilitating individual trajectory estimation from limited repeated measurements. The resulting trajectories and subject-specific occurrence effects are then incorporated into a generalised functional linear model to investigate associations with discrete outcomes.
Simulation studies demonstrate favourable numerical stability and accurate functional estimation, and reveal the adverse effects of ignoring excess zeros or overdispersion. An application to the DIABIMMUNE gut microbiome data illustrates the ability of the proposed method to characterise time-varying microbial associations with infant milk allergy and to guide the construction of parsimonious models when evidence for functional associations is limited.
}


\maketitle


\section{Introduction}
\label{sec:introduction}

The human microbiome plays an important role in health and disease, contributing to immune regulation, metabolic processes, and protection against pathogens \citep{Ruff2020,CaballeroFlores2023}. Longitudinal microbiome studies allow for the characterisation of individual abundance trajectories and the assessment of their time-varying associations with health outcomes, such as allergic diseases and infections \citep{Bunyavanich2016,Taur2012}. However, microbial count data often exhibit excess zeros, overdispersion, and within-subject dependence, while sparse and irregular observations further complicate statistical modelling and inference.

Several statistical methods have been developed to model longitudinal count covariates and assess their associations with health outcomes. \citet{Yang2016} developed a two-stage approach to investigate the time-varying associations between longitudinal count covariates and discrete outcomes. They modelled the longitudinal count process using a hurdle Poisson model and employed natural cubic smoothing splines for functional estimation. However, the Poisson assumption may be restrictive in the presence of overdispersion. 
 More recently, \citet{Wang2021} proposed a zero-inflated negative binomial mixed-effects model for longitudinal count data and incorporated estimated subject-specific random intercepts or slopes into a subsequent regression model. This approach accommodates excess zeros and overdispersion, but it may not adequately capture complex nonlinear trajectories or their dynamic associations with the response. To address these limitations, we propose a two-stage model consisting of a hurdle negative binomial (HNB) model for longitudinal count covariates and a generalised functional linear model for analysing their time-varying associations with outcomes.

Functional principal component analysis (FPCA) provides a parsimonious representation of individual trajectories using a population mean function and a small number of principal component functions that capture the dominant modes of functional variation.
For sparse and irregular longitudinal data, \citet{James2000} developed a reduced-rank FPCA (RR-FPCA) model in which principal component functions are directly estimated within a mixed-effects framework.
\citet{Yao2005} proposed an alternative nonparametric FPCA approach based on local smoothing of the covariance surface and conditional prediction of functional principal component scores, and then established asymptotic properties of the resulting estimators.
Following \citet{Yao2005} in pooling information across subjects to address data sparsity, \citet{Hall2008} extended nonparametric FPCA to non-Gaussian longitudinal data, such as binomial and Poisson observations.
Their estimators of the latent mean and covariance functions were derived using Taylor approximations under a low-variation assumption.
Despite the method's flexibility and computational simplicity, this assumption may be restrictive for longitudinal microbiome data, which are often characterised by substantial between-subject variability \citep{Kodikara2022}.
Subsequently, \citet{Li2018} developed an exponential-family FPCA method employing a low-rank representation of the canonical parameter matrix for regularly spaced generalised functional data.
In microbiome research, \citet{Jiang2022} applied Bayesian multivariate sparse FPCA to characterise multiple microbial trajectories and their dependence structure.
The LorDist method \citep{LorDist2025} combines basis smoothing with FPCA to construct subject-level distances reflecting temporal variation in microbial abundance.

In this paper, we extend the RR-FPCA approach of \citet{James2000} to zero-inflated and overdispersed longitudinal count data within the proposed two-stage framework for time-varying association analysis, referred to as HNB-RRF.
In the first stage, a low-rank functional representation is directly embedded in the positive-count component of an HNB model.
By reducing the number of covariance parameters, RR-FPCA facilitates stable estimation of individual trajectories from sparse and irregular observations without imposing a low-variation assumption.
In the second stage, the estimated subject-specific trajectories and occurrence effects are incorporated into a generalised functional linear model to investigate their associations with discrete outcomes.
The spline basis dimension and the reduced rank are selected using the Akaike information criterion (AIC) and the fraction of variance explained (FVE), respectively.

The remainder of this paper is organised as follows. Section~2 introduces the proposed two-stage model. Section~3 develops the RR-FPCA-based estimation procedures and presents the model selection strategy. Section~4 reports simulation studies evaluating estimation performance and examining the effects of ignoring excess zeros or overdispersion. Section~5 illustrates the proposed approach using the DIABIMMUNE gut microbiome data. Section~6 concludes the paper with a discussion.

\section{The proposed two-stage model}
\label{sec:method}

Motivated by the two-stage framework of \citet{Yang2016}, we extend their first-stage hurdle Poisson model to a hurdle negative binomial (HNB) model to accommodate overdispersion, and incorporate subject-specific features from both the occurrence and positive-count components into a generalised functional linear model to characterise their associations with the discrete response.

\subsection{First stage: Modelling longitudinal count data}
\label{subsec:first_stage}

For the $i$th subject \((i=1,\ldots,n)\), let $R_i$ denote the discrete response, \(Y_{ij}\) the longitudinal count observed for the $i$th subject at time point \(t_{ij}\in\mathcal T\), \(j=1,\ldots,m_i\), and \(Z_{i1},\ldots,Z_{ip}\) time-invariant covariates, where \(\mathcal T\) denotes the observation time domain.

Because $Y_{ij}$ is a zero-inflated, overdispersed count variable, we model its conditional distribution using the HNB model \citep{Mullahy1986}:
\begin{equation}
    P(Y_{ij}=0)=1-\pi_{ij}, \qquad
    P(Y_{ij}=y)
    =
    \pi_{ij}f_{\mathrm{ZTNB}}(y;\mu_{ij},\theta),
    \quad y=1,2,\ldots,
    \label{eq:hnb}
\end{equation}
where \(0<\pi_{ij}<1\), and \(f_{\mathrm{ZTNB}}(\cdot;\mu_{ij},\theta)\) denotes the probability mass function of the zero-truncated negative binomial (ZTNB) distribution,
\begin{equation}
    f_{\mathrm{ZTNB}}(y;\mu_{ij},\theta)
    =
    \frac{
        \displaystyle
        \frac{\Gamma(y+\theta)}
        {\Gamma(\theta)\Gamma(y+1)}
        \left(\frac{\theta}{\theta+\mu_{ij}}\right)^{\theta}
        \left(\frac{\mu_{ij}}{\theta+\mu_{ij}}\right)^y
    }{
        \displaystyle
        1-\left(\frac{\theta}{\theta+\mu_{ij}}\right)^\theta
    },
    \qquad y=1,2,\ldots,
    \label{eq:ztnb}
\end{equation}
with \(\mu_{ij}>0\) the mean parameter of the underlying negative binomial distribution, variance \(\mu_{ij}+\mu_{ij}^{2}/\theta\), and \(\theta>0\) the dispersion parameter. As \(\theta\rightarrow\infty\), the ZTNB distribution converges to the zero-truncated Poisson (ZTP) distribution.

Let \(u_i\) be a subject-specific random effect capturing between-subject heterogeneity in the occurrence of positive longitudinal counts. Similarly to \citet{Yang2016}, the occurrence component $\pi_{ij}$ and the positive-count component $\mu_{ij}$ can be modelled as
\begin{equation}
    \operatorname{logit}(\pi_{ij})
    =
    \alpha_0+u_i, \quad j=1,\ldots,m_i,
    \label{eq:occurrence}
\end{equation}
and
\begin{equation}
    \log(\mu_{ij})=x_0(t_{ij})+X_i(t_{ij}),
    \label{eq:positive}
\end{equation}
where $\alpha_0$ is an unknown constant, $x_i(t)=x_0(t)+X_i(t)$ is the individual latent trajectory, $x_0(t)$ denotes the population-level temporal trajectory, and $X_i(t)$ is a mean-zero subject-specific functional deviation. These latent quantities $u_i$ and $X_i(t)$ allow us to account for potential measurement errors in $Y_{ij}$ arising from sample processing and sequencing in microbiome studies \citep{McLaren2019}. We assume that $u_i$ and $X_i(t)$ are independent. 

\subsection{Second stage: Conditionally modelling the response}
\label{subsec:second_stage}

Conditional on $\boldsymbol Z_i$, $u_i$, and $X_i$, assume that the response $R_i$ follows an exponential family distribution with conditional mean $\eta_i=E(R_i\mid\boldsymbol Z_i,u_i,X_i)$ and link function $g(\cdot)$. The response is related to the covariate vector $\boldsymbol Z_i=(1,Z_{i1},\ldots,Z_{ip})^{\top}$, the occurrence effect $u_i$, and the subject-specific functional deviation $X_i(t)$ through the following generalised functional linear model:
\begin{equation}
    g(\eta_i)
    =
    \boldsymbol Z_i^{\top}\boldsymbol{\delta}
    +
    u_i\beta
    +
    \int_{\mathcal T}X_i(t)\gamma(t)\,dt,
    \label{eq:stage2}
\end{equation}
where $\boldsymbol{\delta}=(\delta_0,\delta_1,\ldots,\delta_p)^{\top}$ is the coefficient vector for $\boldsymbol Z_i$, $\beta$ is the coefficient associated with $u_i$, and $\gamma(t)$ is the time-varying coefficient function. Since $\int_{\mathcal T}x_0(t)\gamma(t)\,dt$ is constant across subjects, it can be absorbed into the intercept $\delta_0$, yielding a parameterisation in terms of the subject-specific functional deviation $X_i(t)$ rather than the individual latent trajectory $x_i(t)$, as in \citet{Wei2014}.

\section{Estimation procedure}
\label{sec:estimation}

In this section, we develop an estimation  procedure for   the proposed two-stage model.

\subsection{First-stage estimation of $\alpha_0$ and prediction of $u_i$}

\label{subsec:occurrence_estimation}

For the occurrence model in~\eqref{eq:occurrence}, define $B_{ij}=I(Y_{ij}>0)$. Conditional on $u_i$, the indicators $B_{ij}$ are assumed to be independent across observation times, and the likelihood contribution of subject $i$ is
\begin{equation}
    L_i^{(0)}(u_i)
    =
    \prod_{j=1}^{m_i}
    \pi_{ij}(u_i)^{B_{ij}}
    \{1-\pi_{ij}(u_i)\}^{1-B_{ij}},
    \label{eq:occ_conditional_likelihood}
\end{equation}
Integrating out the random effects and assuming independence across subjects yields the marginal likelihood
\begin{equation}
    L^{(0)}(\alpha_0,\sigma_u^2)
    =
    \prod_{i=1}^{n}
    \int_{\mathbb R}
    L_i^{(0)}(u)
    p_u(u;\sigma_u^2)\,du,
    \label{eq:occ_marginal_likelihood}
\end{equation}
where $p_u(\cdot;\sigma_u^2)$ denotes the probability density function of $u_i$. The parameters $\alpha_0$ and $\sigma_u^2$ are estimated by maximising the Laplace-approximated marginal likelihood in~\eqref{eq:occ_marginal_likelihood}, which provides a computationally tractable likelihood-based approach for the random-intercept model specified above, requiring only one-dimensional integration and avoiding potential approximation bias arising from the local linearisation underlying penalised quasi-likelihood (PQL) \citep{BreslowClayton1993,Yang2016}. The random effect $u_i$ is predicted by its empirical Bayes conditional mode, denoted by $\widehat u_i$. Details are provided in Section~S1 of the supplementary material.

\subsection{First-stage estimation of $x_0(t)$ and $X_i(t)$}
\label{subsec:positive_estimation}

To estimate $x_0(t)$ and $X_i(t)$ in the positive-count component of the first stage, we employ  a reduced-rank FPCA method \citep{James2000} to simplify covariance estimation and improve estimation stability under sparse and irregular longitudinal observations.


Assume that the mean-zero subject-specific trajectories $X_i(t)$ in  (\ref{eq:positive}) are independent realisations of a smooth random function with mean zero and covariance function $C(s,t)=\operatorname{Cov}\{X_i(s),X_i(t)\}$. Suppose that there exists an orthogonal expansion (in the $L^2$ sense) of $C(s,t)$ in terms of eigenfunctions $\phi_k(t)$ and eigenvalues $\lambda_k$, i.e., $C(s,t)=\sum_{k=1}^{\infty}\lambda_k\phi_k(s)\phi_k(t)$, $s,t\in\mathcal T$, where $\lambda_1\geq\lambda_2\geq\cdots\geq 0$ and $\sum_{k=1}^{\infty}\lambda_k<\infty$. By the Karhunen--Lo\`eve expansion, $X_i(t)$ can be represented as $X_i(t)=\sum_{k=1}^{\infty}\xi_{ik}\phi_k(t)$, where the functional principal component (FPC) scores $\xi_{ik}=\int_{\mathcal T}X_i(t)\phi_k(t)\,dt$ are uncorrelated random variables with mean zero and variance $E(\xi_{ik}^2)=\lambda_k$. In practice, the dominant modes of functional variation can often be characterised by a small number of principal components. We therefore approximate $X_i(t)$   in (\ref{eq:positive}) by retaining the first $K$ components, yielding the reduced-rank model   
\begin{equation}
    \log(\mu_{ij})
    =
    x_0(t_{ij})
    +
    \sum_{k=1}^{K}\xi_{ik}\phi_k(t_{ij})
    =
    x_0(t_{ij})
    +
    \boldsymbol{\phi}(t_{ij})^{\top}\boldsymbol{\xi}_i,
    \label{eq:rr_functional_expansion}
\end{equation}
where $\boldsymbol{\phi}(t)=\{\phi_1(t),\ldots,\phi_K(t)\}^{\top}$ and $\boldsymbol{\xi}_i=(\xi_{i1},\ldots,\xi_{iK})^{\top}$. The principal component functions satisfy $\int_{\mathcal T}\phi_k(t)\phi_l(t)\,dt=\delta_{kl}$, where $\delta_{kl}$ denotes the Kronecker delta, and $\operatorname{Cov}(\boldsymbol{\xi}_i)=\boldsymbol{\Lambda}=\operatorname{diag}(\lambda_1,\ldots,\lambda_K)$.

To obtain smooth estimates of the population mean function $x_0(t)$ and the principal component functions $\phi_k(t)$, we represent them using natural cubic splines \citep{Silverman1985,GreenSilverman1994}. Let $\mathbf B_q(t)=(B_1(t),\ldots,B_q(t))^{\top}$ denote a vector of $q$ spline basis functions. Then
\[
    x_0(t)=\mathbf B_q(t)^{\top}\boldsymbol{\eta},
    \qquad
    \boldsymbol{\phi}(t)^{\top}=\mathbf B_q(t)^{\top}\boldsymbol{\Theta},
\]
where $\boldsymbol{\eta}$ and $\boldsymbol{\Theta}=(\boldsymbol{\theta}_1,\ldots,\boldsymbol{\theta}_K)$ are the spline coefficient vector and matrix of dimensions $q$ and $q\times K$, respectively. Model~\eqref{eq:rr_functional_expansion} can thus be written as
\begin{equation}
    \log(\mu_{ij})
    =
    \mathbf B_q(t_{ij})^{\top}\boldsymbol{\eta}
    +
    \mathbf B_q(t_{ij})^{\top}\boldsymbol{\Theta}\boldsymbol{\xi}_i,
    \label{eq:rr_spline_expansion}
\end{equation}
where the orthonormality condition on the principal component functions is equivalent to $\boldsymbol{\Theta}^{\top}\mathbf G\boldsymbol{\Theta}=\mathbf I_K$, with $\mathbf G=\int_{\mathcal T}\mathbf B_q(t)\mathbf B_q(t)^{\top}\,dt$ denoting the Gram matrix of the spline basis.

However, direct fitting of model~\eqref{eq:rr_spline_expansion} requires constrained optimisation. To simplify estimation, we reparameterise the covariance structure. Let $\mathbf a_i=\boldsymbol{\Theta}\boldsymbol{\xi}_i$ denote the random spline coefficient vector, with mean zero and covariance matrix $\boldsymbol{\Sigma}=\boldsymbol{\Theta}\boldsymbol{\Lambda}\boldsymbol{\Theta}^{\top}$. By defining $\mathbf L=\boldsymbol{\Theta}\boldsymbol{\Lambda}^{1/2}$, we can express $\boldsymbol{\Sigma}$ as $\mathbf L\mathbf L^{\top}$. This factorisation guarantees that $\boldsymbol{\Sigma}$ is positive semidefinite with rank at most $K$ and avoids the need to impose the orthonormality constraint on $\boldsymbol{\Theta}$ during estimation.
Accordingly, $\mathbf a_i$ can be represented as $\mathbf L\mathbf v_i$, where $\mathbf v_i=\boldsymbol{\Lambda}^{-1/2}\boldsymbol{\xi}_i$ denotes the standardised FPC scores, satisfying $E(\mathbf v_i)=\mathbf 0$ and $\operatorname{Cov}(\mathbf v_i)=\mathbf I_K$. The resulting model has the form
\begin{equation}
    \log(\mu_{ij})
    =
    \mathbf B_q(t_{ij})^{\top}\boldsymbol{\eta}
    +
    \mathbf B_q(t_{ij})^{\top}\mathbf L\mathbf v_i.
    \label{eq:rr_positive}
\end{equation}

{


We estimate the unknown parameters $\boldsymbol{\eta}$, $\mathbf L$ and $\theta$ by maximum likelihood. Conditional on $\mathbf v_i$, the positive counts are assumed to be independent across observation times, and the likelihood contribution of subject $i$ is $L_i^+(\boldsymbol{\eta},\mathbf L,\theta\mid\mathbf v_i)=\prod_{j:Y_{ij}>0}f_{\mathrm{ZTNB}}\{Y_{ij};\mu_{ij}(\mathbf v_i),\theta\}$, where $\mu_{ij}(\mathbf v_i)$ is obtained from \eqref{eq:rr_positive}. Integrating out the random effects gives the marginal likelihood
\[
    L^+(\boldsymbol{\eta},\mathbf L,\theta)
    =
    \prod_{i=1}^{n}
    \int_{\mathbb R^K}
    L_i^+(\boldsymbol{\eta},\mathbf L,\theta\mid\mathbf v_i)
    p(\mathbf v_i)\,d\mathbf v_i,
\]
where $p(\mathbf v_i)$ denotes the density of $\mathbf v_i$. As the marginal likelihood is analytically intractable, parameter estimates are obtained by maximising the Laplace-approximated marginal log-likelihood, and the random effects are predicted using the conditional modes $\widehat{\mathbf v}_i$.


We then obtain $\widehat{x}_0(t)=\mathbf B_q(t)^{\top}\widehat{\boldsymbol{\eta}}$ and $\widehat C(s,t)=\mathbf B_q(s)^{\top}\widehat{\boldsymbol{\Sigma}}\mathbf B_q(t)$, where $\widehat{\boldsymbol{\Sigma}}=\widehat{\mathbf L}\widehat{\mathbf L}^{\top}$. The eigenvalues and principal component functions are determined by the covariance operator. Substituting the spline representations into the eigenvalue equation $\int_{\mathcal T}C(s,t)\phi_k(t)\,dt=\lambda_k\phi_k(s)$ gives $\boldsymbol{\Sigma}\mathbf G\boldsymbol{\theta}_k=\lambda_k\boldsymbol{\theta}_k$. To get the required principal components, we define $\mathbf u_k=\mathbf G^{1/2}\boldsymbol{\theta}_k$ and solve the equivalent symmetric eigenvalue problem $\mathbf G^{1/2}\boldsymbol{\Sigma}\mathbf G^{1/2}\mathbf u_k=\lambda_k\mathbf u_k$ \citep{RamsaySilverman2005}. Let $\widehat{\lambda}_1\geq\cdots\geq\widehat{\lambda}_K\geq 0$ be the $K$ largest eigenvalues of $\mathbf G^{1/2}\widehat{\boldsymbol{\Sigma}}\mathbf G^{1/2}$ and $\widehat{\mathbf u}_1,\ldots,\widehat{\mathbf u}_K$ the corresponding orthonormal eigenvectors. 
The principal component functions are recovered as
\begin{equation}
    \widehat{\phi}_k(t)
    =
    \mathbf B_q(t)^{\top}\mathbf G^{-1/2}\widehat{\mathbf u}_k,
    \qquad k=1,\ldots,K,
    \label{eq:rr_eigenfunctions}
\end{equation}
which satisfy $\int_{\mathcal T}\widehat{\phi}_k(t)\widehat{\phi}_l(t)\,dt=\delta_{kl}$.
}

The estimation procedure involves two tuning parameters: the spline basis dimension $q$ and the reduced rank $K$, which control the flexibility of the functional representation and the dimension of subject-specific functional variation, respectively. We first fit the model for each $q\in\mathcal Q$ with an initial rank $K_q=\min(K_{\max},q-1)$, where $\mathcal Q$ is a candidate set and $K_{\max}$ is a prespecified upper bound. The spline basis dimension $\widehat q$ is chosen by minimising AIC. Using the eigenvalues from the corresponding fitted model, we determine $\widehat K$ as the smallest number of principal components required to reach a prespecified cumulative FVE threshold $\tau$. If $\widehat K<K_{\widehat q}$, the model is refitted with the selected rank.

For the final model with $\widehat q$ and $\widehat K$, the FPC scores are predicted by
\begin{equation}
    \widehat{\xi}_{ik}
    =
    \widehat{\mathbf a}_i^{\top}\mathbf G^{1/2}\widehat{\mathbf u}_k,
    \qquad k=1,\ldots,\widehat K,
    \label{eq:rr_fpca_scores}
\end{equation}
where $\widehat{\mathbf a}_i=\widehat{\mathbf L}\widehat{\mathbf v}_i$. The subject-specific functional deviations are then approximated by $\widehat X_i(t)=\sum_{k=1}^{\widehat K}\widehat{\xi}_{ik}\widehat{\phi}_k(t)$.
In practice, some subjects may have zero counts at all observation times.
In this case, $u_i$ can be predicted from the occurrence component, whereas no positive-count observations are available for predicting $X_i(t)$.
For such subjects, we set the predicted FPC scores to zero, giving $\widehat{x}_i(t)=\widehat{x}_0(t)$, as in \citet{Yang2016}.

\begin{remark}
\citet{Yang2016} employed natural cubic smoothing splines to estimate the infinite-dimensional functions in their two-stage model. Extending the ZTP model to the ZTNB model in \eqref{eq:ztnb} introduces an additional dispersion parameter, which may complicate its separate estimation from the random-effects variance components when positive-count observations are sparse. A reduced-rank representation provides a parsimonious characterisation of subject-specific functional variation $X_i(t)$, potentially improving estimation stability under sparse and irregular longitudinal observations \citep{James2000,Yao2005}. Motivated by these considerations, we adopt the RR-FPCA approach.
\end{remark}

 {In addition to the proposed RR-FPCA approach for estimating $X_i(t)$, we also consider the related  mixed-effects functional principal component analysis (ME-FPCA) approach \citep{RiceWu2001, Yang2016} for comparison, which first estimates an unstructured covariance matrix for the spline random-effects coefficients and then performs FPCA. Further details of ME-FPCA and its relationship to RR-FPCA are provided in Section~S2 of the Supplementary Material.}

\subsection{Second-stage estimation of $\boldsymbol{\delta}$, $\beta$, and $\gamma(t)$}
\label{subsec:second_stage_estimation}

To obtain a finite-dimensional representation of the second-stage model, we project the coefficient function $\gamma(t)$ onto the subspace spanned by the first $\widehat K$ estimated eigenfunctions \citep{MullerStadtmuller2005}. Specifically, $\gamma(t)$ is approximated by
\[
    \gamma^{(\widehat K)}(t)
    =
    \sum_{k=1}^{\widehat K}\gamma_k\widehat\phi_k(t),
\]
where $\gamma_k=\int_{\mathcal T}\gamma(t)\widehat\phi_k(t)\,dt$. Substituting the first-stage estimates $\widehat u_i$ and $\widehat X_i(t)$ into \eqref{eq:stage2} and using the orthonormality of the estimated eigenfunctions, the second-stage model reduces to the following form:
\begin{equation}
    g(\eta_i)
    =
    \boldsymbol Z_i^{\top}\boldsymbol{\delta}
    +
    \beta\widehat u_i
    +
    \sum_{k=1}^{\widehat K}\widehat\xi_{ik}\gamma_k.
    \label{eq:stage2_estimated}
\end{equation}

The estimates $\widehat{\boldsymbol{\delta}}$, $\widehat{\beta}$, and $\widehat{\boldsymbol{\gamma}}=(\widehat\gamma_1,\ldots,\widehat\gamma_{\widehat K})^{\top}$ are obtained using iteratively reweighted least squares (IRLS) to maximise the likelihood under model \eqref{eq:stage2_estimated}.
The coefficient function is then estimated as
\[
    \widehat\gamma^{(\widehat K)}(t)
    =
    \sum_{k=1}^{\widehat K}\widehat\gamma_k\widehat\phi_k(t).
\]

\section{Simulation studies}
\label{sec:simulation}

We conducted two simulation experiments to evaluate the finite-sample performance of the proposed model. The first experiment compared the two-stage hurdle negative binomial reduced-rank functional (HNB-RRF) and mixed-effects functional (HNB-MEF) models, which employ RR-FPCA and ME-FPCA respectively for functional estimation in the positive-count component of the first stage. Both follow the same estimation procedures for the occurrence component and the second stage. Estimation accuracy and numerical stability were assessed across different sample sizes and numbers of repeated measurements, including sparse and irregular observation settings. The second experiment was motivated by the prevalence of excess zeros and overdispersion in microbiome sequencing count data \citep{Hu2018} and was designed to investigate the consequences of ignoring these features when modelling longitudinal count covariates.

The two experiments shared the following main data-generating mechanism. For each subject $i=1,\ldots,n$, the number of repeated measurements $m_i$ was drawn from a discrete uniform (DU) distribution, and the observation times $t_{ij}$, $j=1,\ldots,m_i$, were independently sampled from $\operatorname{Unif}(0,1)$. The occurrence random effects were independently generated as $u_i\sim N(0,\sigma_u^2)$, and the population trajectory was specified as $x_0(t)=1+0.5\sin(\pi t)+0.3t$.

The subject-specific functional deviation was generated as
\begin{equation}
    X_i(t)=\sum_{k=1}^{K_0}\xi_{ik}\phi_k(t),\qquad
    \xi_{ik}\stackrel{\mathrm{ind}}{\sim}N(0,\lambda_k),
    \label{eq:sim_functional_process}
\end{equation}
where $K_0=3$. The eigenfunctions $\phi_k(t)$ were constructed as linear combinations of a six-dimensional natural cubic spline basis with four equally spaced interior knots, followed by orthonormalisation with respect to the $L^2$ inner product. The eigenvalues were set to $(\lambda_1,\lambda_2,\lambda_3)=(1,0.5,0.02)$, so that the first two components accounted for approximately $98.7\%$ of the total functional variation, corresponding to an effective rank of $K^\star=2$ under the $95\%$ FVE criterion. The occurrence random effects $u_i$ and the FPC scores $\xi_{ik}$ were generated independently.
Longitudinal counts $Y_{ij}$ were then generated from the HNB model in \eqref{eq:hnb}. The marginal probability of zeros $p_0$ was controlled by varying the occurrence intercept $\alpha_0$.

For the second stage, a binary covariate was independently generated as $Z_i\sim\operatorname{Bernoulli}(0.5)$. The binary response $R_i$ was generated from the generalised functional linear model in \eqref{eq:stage2} with a logit link, where $\delta_0=-1.5$, $\delta_1=1.5$, $\beta=1.25$, and the true time-varying coefficient function was specified as $\gamma(t)=0.7\phi_1(t)-0.5\phi_2(t)$.

Each scenario was evaluated using 100 Monte Carlo replications. Estimation accuracy was assessed using the Monte Carlo means, standard deviations (SDs), and mean squared errors (MSEs) of scalar parameter estimates, together with the mean integrated squared errors (MISEs) of the population trajectory $x_0(t)$, subject-specific functional deviations $X_i(t)$, covariance function $C(s,t)$, and time-varying coefficient function $\gamma(t)$. Numerical stability was assessed using fitting success rates. Estimation summaries were calculated across successful replications, whereas fitting success rates were based on all Monte Carlo replications.

\subsection{Finite-sample comparison of HNB-RRF and HNB-MEF}
\label{subsec:sim_exp1}

In the main simulation setting, we considered sample sizes $n\in\{100,200\}$, with $m_i\sim\operatorname{DU}\{6,\ldots,10\}$ or $\operatorname{DU}\{11,\ldots,15\}$. The parameters were fixed at $\alpha_0=0$ (corresponding to $p_0=0.50$), $\sigma_u^2=1$ and $\theta=5$. We also examined three additional simulation settings involving higher-rank latent functional processes, alternative eigenfunction structures and a data-generating mechanism calibrated to real data. Details and results are provided in Section~S3.1 of the Supplementary Material.

Table~\ref{tab:sim_exp1} summarises the results for the main simulation setting. HNB-RRF achieved a fitting success rate of 100\% across all four scenarios, compared with 59--89\% for HNB-MEF, indicating greater numerical stability. In the first stage, both models performed comparably in estimating $\alpha_0$ and $\sigma_u^2$, whereas HNB-RRF provided more accurate estimates of $\theta$, which was systematically underestimated by HNB-MEF. In the second stage, estimation accuracy for the scalar regression coefficients was similar across models, with errors tending to decrease as the sample size and number of repeated measurements increased.

\begin{center}
    \textbf{Put Table~\ref{tab:sim_exp1} here}
\end{center}

\begin{figure}[htbp]
    \centering
    \includegraphics[width=\textwidth]{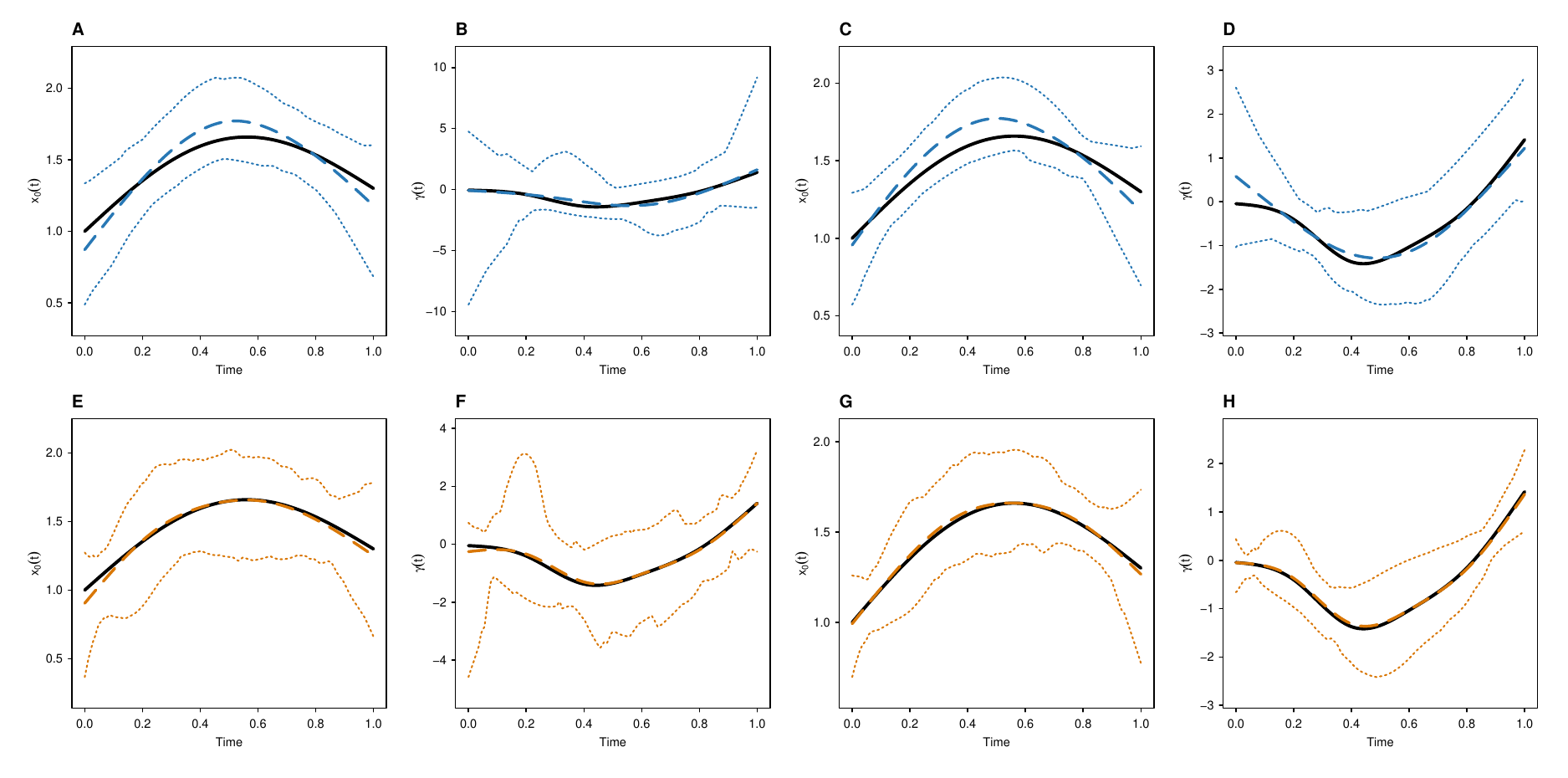}
    \caption{Estimates of $x_0(t)$ and $\gamma(t)$ from HNB-MEF (A--D) and HNB-RRF (E--H) for $n\in\{100,200\}$, $m_i\sim\operatorname{DU}\{6,\ldots,10\}$, $p_0=0.50$ and $\theta=5$. Within each row, the first and second pairs of panels correspond to $n=100$ and $n=200$, respectively. Black solid lines denote the true functions, blue (HNB-MEF) and orange (HNB-RRF) long-dashed lines denote the pointwise mean estimates, and short-dashed lines of the same colours denote the pointwise 2.5th and 97.5th empirical percentiles across successful Monte Carlo replications.}
    \label{fig:sim_exp1}
    \figalttext{Eight line plots arranged in two rows and four columns, comparing estimated population trajectories and time-varying coefficient functions against their true curves at two sample sizes.}
\end{figure}

For functional estimation, HNB-RRF generally had smaller MISEs for $x_0(t)$ than HNB-MEF. The relative reductions in MISE ranged from 24 to 37\% for $X_i(t)$, 68 to 85\% for $C(s,t)$ and 31 to 69\% for $\gamma(t)$. Figure~\ref{fig:sim_exp1} shows the estimates of $x_0(t)$ and $\gamma(t)$ under sparse observations ($m_i\sim\operatorname{DU}\{6,\ldots,10\}$), with closer agreement between the estimated and true $\gamma(t)$ under HNB-RRF. The corresponding estimates for denser observations are shown in Supplementary Figure~S1. For model selection, we used $\mathcal Q=\{3,\ldots,7\}$ and $\tau=0.95$ for both models, with $K_{\max}=3$ for HNB-RRF. As shown in Supplementary Table~S1, HNB-RRF selected the target effective rank $K^\star=2$ in 85--100\% of successful replications, reaching 100\% when $n=200$, compared with 84.7--95.5\% for HNB-MEF.

\subsection{Effects of ignoring excess zeros and overdispersion}
\label{subsec:sim_exp2}

To investigate the effects of ignoring excess zeros and overdispersion, we compared HNB-RRF with two alternatives: the two-stage negative binomial reduced-rank functional (NB-RRF) model, which replaces the HNB distribution in \eqref{eq:hnb} with the negative binomial (NB) distribution and excludes the occurrence effect from \eqref{eq:stage2}, and the two-stage hurdle Poisson reduced-rank functional (HP-RRF) model, which replaces ZTNB with ZTP in \eqref{eq:ztnb}. Both models followed the estimation procedures for HNB-RRF, with a reduced-rank approach for functional estimation. Here, we focused on the sparse observation scenario ($m_i\sim\operatorname{DU}\{6,\ldots,10\}$), with $n\in\{100,200\}$.

We considered $\alpha_0\in\{1,0,-1\}$ (corresponding to approximately $30\%$, $50\%$ and $70\%$ zeros, respectively) with $\theta=5$ for the comparison with NB-RRF, and $\theta\in\{2,5,10\}$ with $\alpha_0=0$ for the comparison with HP-RRF. All other data-generating specifications and model selection procedures remained the same. The results for $n=200$ are presented below, with those for $n=100$ reported in Section~S3.2 of the Supplementary Material.

Table~\ref{tab:sim_exp2}(a) shows that HNB-RRF yields smaller MISEs than NB-RRF for $x_0(t)$, $X_i(t)$, $C(s,t)$ and $\gamma(t)$, with the differences widening as the proportion of zeros increases. In particular, the MISE of $\gamma(t)$ under NB-RRF increases from 3.3737 to 14.8073 as the proportion of zeros rises from $30\%$ to $70\%$. The smaller estimates of $\theta$ under NB-RRF suggest that excess zeros are partly accommodated through increased negative binomial dispersion. Relative to HP-RRF (Table~\ref{tab:sim_exp2}(b)), HNB-RRF also yields smaller MISEs for all four functions, particularly for $X_i(t)$ and $C(s,t)$ when $\theta=2$, whereas the MSEs of the second-stage scalar regression coefficients are comparable.

\begin{center}
    \textbf{Put Table~\ref{tab:sim_exp2} here}
\end{center}

\begin{figure}[htbp]
    \centering
    \includegraphics[width=0.85\textwidth]{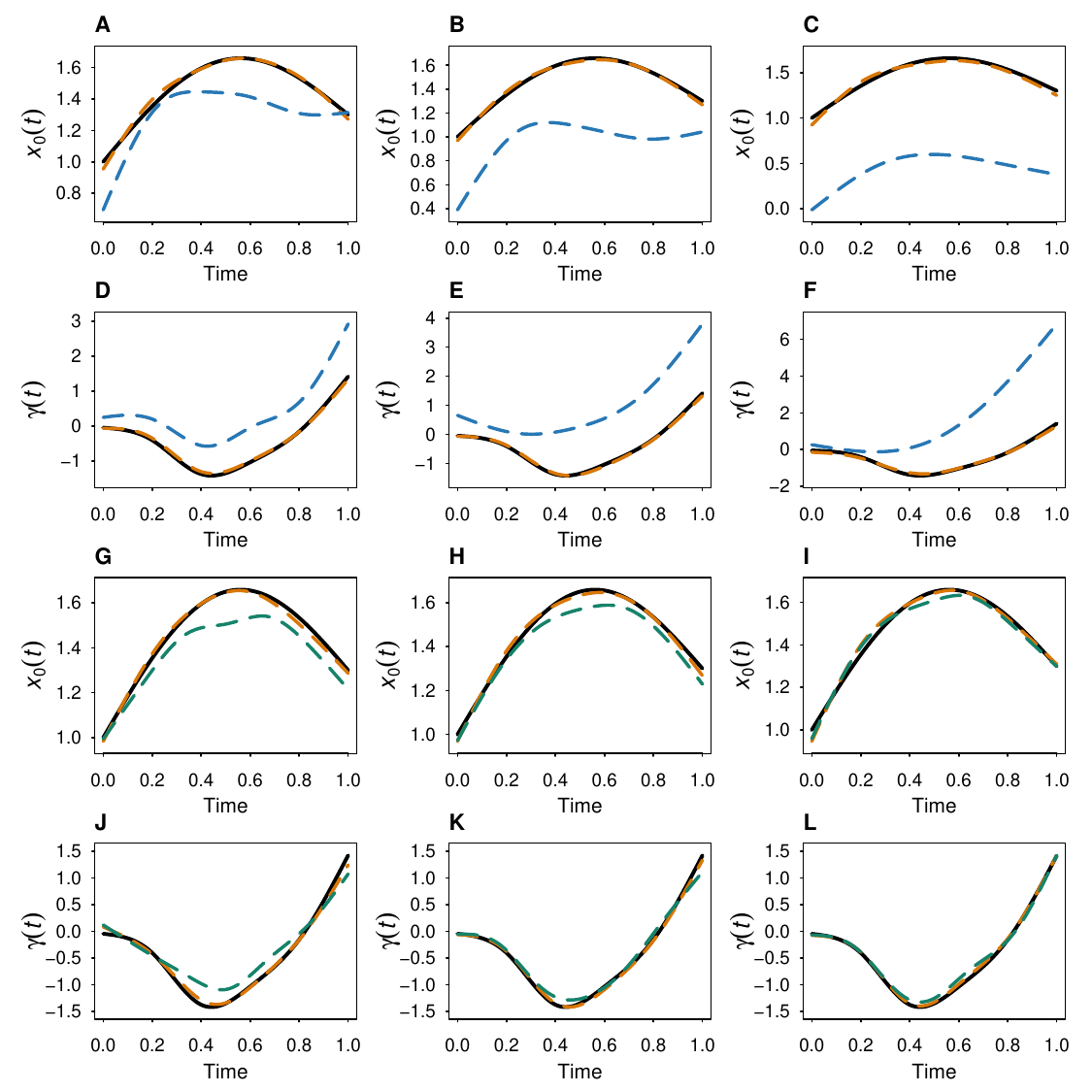}
    \caption{Estimates of $x_0(t)$ and $\gamma(t)$ from HNB-RRF and NB-RRF under varying proportions of zeros (A--F, $\theta=5$), and from HNB-RRF and HP-RRF under varying levels of overdispersion (G--L, $p_0=0.50$), for $n=200$ and $m_i\sim\operatorname{DU}\{6,\ldots,10\}$. From left to right, the columns correspond to $p_0=0.30$, $0.50$ and $0.70$ in the upper two rows and $\theta=2$, $5$ and $10$ in the lower two rows, respectively. Black solid lines denote the true functions, and orange (HNB-RRF), blue (NB-RRF) and green (HP-RRF) long-dashed lines denote the pointwise mean estimates across successful Monte Carlo replications.}
    \label{fig:sim_exp2_n200}
    \figalttext{Twelve line plots arranged in four rows and three columns, comparing estimated population trajectories and time-varying coefficient functions with their true curves under different distributional settings.}
\end{figure}

All three models achieve $100\%$ fitting success across the scenarios considered. Figure~\ref{fig:sim_exp2_n200} illustrates the estimation results for $x_0(t)$ and $\gamma(t)$. The results for $n=100$ show similar patterns.

\section{Application to the DIABIMMUNE study}
\label{sec:application}

\subsection{Data description}
\label{subsec:data_description}

The gut microbiome plays an important role in immune system development during early life, and alterations in its composition have been associated with childhood allergic diseases \cite{Donald2023,Hoskinson2023}. In particular, previous work has suggested that associations between early-life gut microbiome composition and milk allergy resolution may be age-dependent \cite{Bunyavanich2016}. We apply the proposed model to longitudinal gut microbiome data from the DIABIMMUNE study \cite{Vatanen2016} to investigate the associations of microbial occurrence and longitudinal abundance with milk allergy, allowing the abundance associations to vary over time.

\begin{figure}[htbp]
    \centering
    \includegraphics[width=\textwidth]{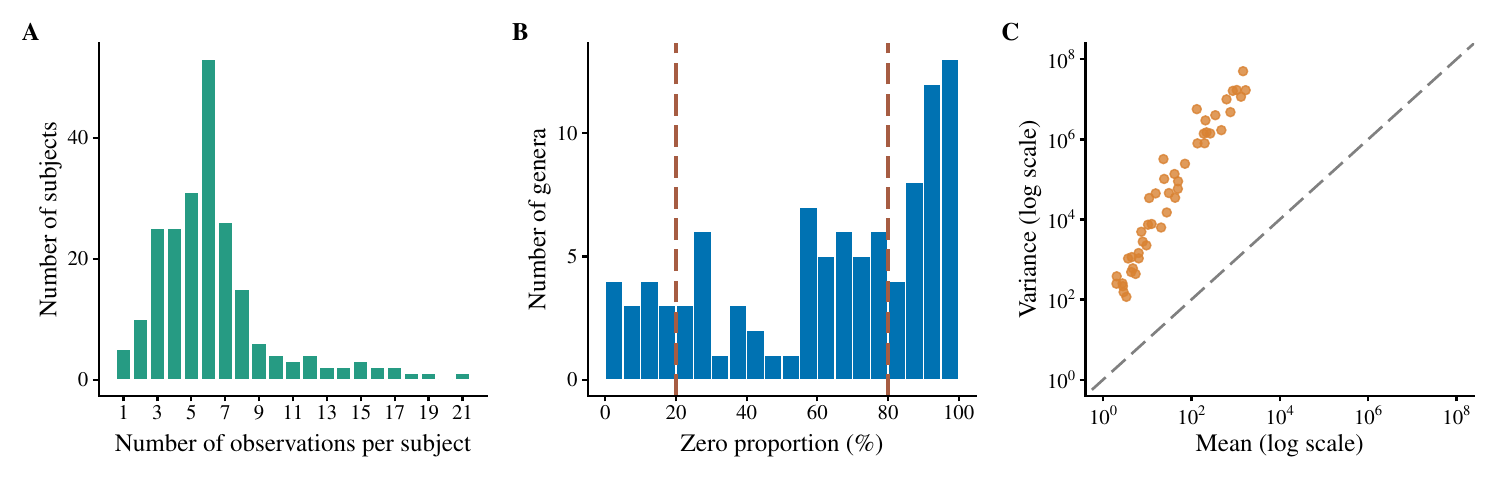}
    \caption{Descriptive characteristics of the DIABIMMUNE gut microbiome data. (A) Distribution of the number of observations per subject. (B) Distribution of zero proportions across the 97 candidate genera, with dashed lines indicating the screening thresholds of 20\% and 80\%. (C) Mean--variance relationship of microbial counts across the 46 retained genera on logarithmic scales, with the dashed line indicating equality of the mean and variance.}
    \label{fig:diabimmune_data}
    \figalttext{A right-skewed distribution of observation counts, a histogram showing widely varying zero proportions, and a scatter plot with all points above the mean--variance equality line.}
\end{figure}

The study subcohort comprised 222 infants, with 74 each from Finland, Estonia, and Russian Karelia, who were followed from birth to three years of age with monthly stool sampling and collection of clinical information. The original gut microbiome dataset comprised 1,584 samples profiled by sequencing the V4 region of the 16S rRNA gene. Given that milk allergy status was assessed at two years of age, we focused on the first 24 months of life, yielding 1,373 observations from 221 subjects. The number of observations per subject ranged from 1 to 21, with a median of 6, and 79.2\% of subjects had at most seven observations (Figure~\ref{fig:diabimmune_data}(A)).

Relative abundances were aggregated at the genus level, and microbial counts were reconstructed by multiplying them by the corresponding sequencing depths and rounding to the nearest integer. Zero proportions varied considerably across genera (Figure~\ref{fig:diabimmune_data}(B)). Following similar screening strategies in microbiome studies \cite{Dong2020,Jiang2023,Wang2025}, we retained genera with zero proportions between 20\% and 80\% and positive counts in at least 50 subjects. Of the 97 candidate genera, 46 satisfied both criteria, with zero proportions ranging from 21.19\% to 79.39\% and an overall zero proportion of 54.56\%. The empirical variances substantially exceeded the corresponding means across the retained genera, indicating pronounced marginal overdispersion (Figure~\ref{fig:diabimmune_data}(C)).

Milk allergy status was available for 203 subjects, of whom 53 had milk allergy and 150 did not. We adjusted for country, mode of delivery, and the number of antibiotic treatments during the first year of life. These covariates have previously been associated with gut microbiome composition \cite{Vatanen2016}, while delivery mode and early-life antibiotic exposure have also been linked to childhood allergic diseases \cite{Yang2023,Ahmadizar2018}.

\subsection{Model fitting}
\label{subsec:model_fitting}

We fitted HNB-MEF and HNB-RRF to each of the 46 retained genera. In the first stage, to account for variation in sequencing depth across samples, we adopted an approach similar to that of \citet{Qiao2023}, including $\log(T_{ij})$ as a covariate in the occurrence component and as an offset in the positive-count component, where $T_{ij}$ denotes the total number of sequencing reads for subject $i$ at time $t_{ij}$. Model selection was performed as described in Section~\ref{subsec:positive_estimation}. We used $\mathcal Q=\{3,\ldots,7\}$ and $\tau=0.95$ for both models, with $K_{\max}=4$ for HNB-RRF, as this specification yielded the lowest mean AIC (Section~S4.1 of the Supplementary Material).

\begin{figure}[htbp]
    \centering
    \includegraphics[width=0.9\textwidth]{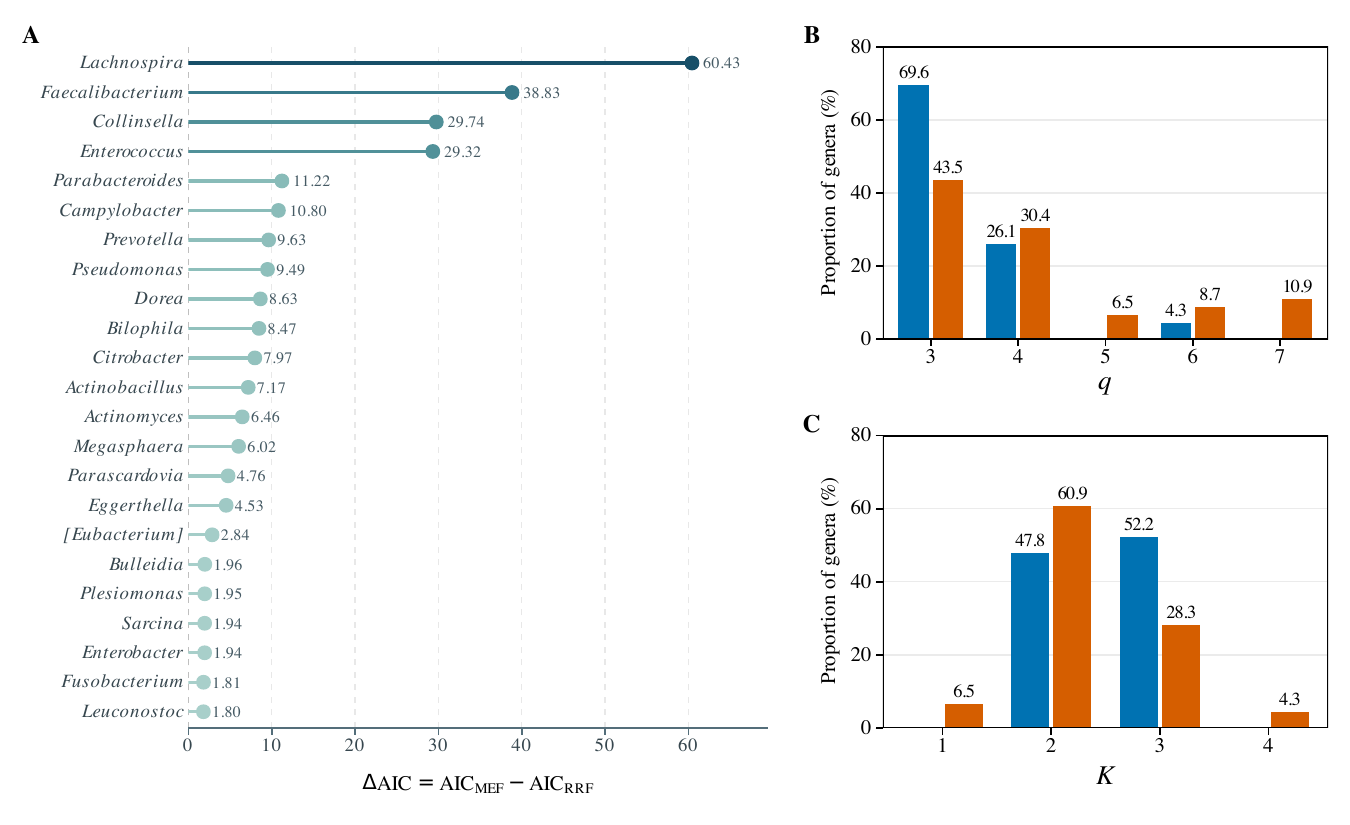}
    \caption{Model fitting and dimension selection under HNB-MEF and HNB-RRF. (A) Differences in first-stage AIC ($\Delta\mathrm{AIC}=\mathrm{AIC}_{\mathrm{HNB-MEF}}-\mathrm{AIC}_{\mathrm{HNB-RRF}}$) for the 23 genera successfully fitted by both models, with positive values favouring HNB-RRF. (B)--(C) Proportions of genera by selected spline basis dimension $q$ and number of retained functional principal components $K$, respectively, among successful fits under HNB-MEF (blue; 23 genera) and HNB-RRF (orange; 46 genera).}
    \label{fig:diabimmune_model_fitting}
    \figalttext{A lollipop plot shows uniformly positive AIC differences. Grouped bar charts show a wider range of selected spline basis dimensions for HNB-RRF, with retained component counts concentrated at two and three.}
\end{figure}

In the second stage, the estimated occurrence random effects and functional principal component scores were incorporated into the generalised functional linear model in \eqref{eq:stage2} with a logit link. Pointwise 95\% confidence intervals for $x_0(t)$ and $\gamma(t)$ were constructed based on the covariance matrices of the corresponding coefficient estimators. The fitting success rates were 50\% for HNB-MEF and 100\% for HNB-RRF. Among the 23 genera successfully fitted by both models, HNB-RRF yielded lower first-stage AIC values in all cases (Figure~\ref{fig:diabimmune_model_fitting}(A)).

The selected spline basis dimension was predominantly 3 or 4 for HNB-MEF, whereas it ranged from 3 to 7 for HNB-RRF (Figure~\ref{fig:diabimmune_model_fitting}(B)). For HNB-RRF, two or three functional principal components were retained for 41 of the 46 genera (89.1\%), as shown in Figure~\ref{fig:diabimmune_model_fitting}(C). The reduced-rank formulation thus allows for flexible modelling of temporal trajectories while maintaining a parsimonious representation of between-subject variation.

\subsection{Results}
\label{subsec:results}

We first examined the associations between the adjustment covariates and milk allergy. Across the successfully fitted genera under both models, children from Russian Karelia had significantly lower odds of milk allergy than those from Estonia, whereas no significant difference was found between Finland and Estonia. This geographical pattern is broadly consistent with the differences in disease prevalence across the three countries reported in the original DIABIMMUNE study \cite{Vatanen2016}. Neither delivery mode nor the number of antibiotic treatments during the first year of life was significantly associated with milk allergy.

For microbial occurrence, we applied the Benjamini--Hochberg procedure \cite{BenjaminiHochberg1995} to the $p$-values for testing $\beta=0$ across the successfully fitted genera separately for each model. At a false discovery rate (FDR) level of 10\%, both models identified significant negative associations with milk allergy for \textit{Bulleidia} and \textit{Prevotella}, with similar estimates of $\beta$ (Table~\ref{tab:diabimmune_occurrence}). A greater propensity for the occurrence of these genera was thus associated with lower odds of milk allergy. These results are broadly consistent with previous allergy-related microbiome studies. In particular, \textit{Prevotella} was less abundant in children with food sensitisation \cite{Chen2016}, and maternal carriage of \textit{Prevotella copri} during pregnancy has been inversely associated with food allergy in offspring \cite{Vuillermin2020}.

\begin{center}
    \textbf{Put Table~\ref{tab:diabimmune_occurrence} here}
\end{center}

The estimated associations between microbial abundance and milk allergy varied across genera and over time. Here, we consider \textit{Enterobacter}, which has previously been associated with persistent milk allergy in childhood \cite{Bunyavanich2016} and for which the estimated coefficient function changed sign over the observation period. Both models selected $q=4$ and $K=3$ and yielded similar functional estimates. We therefore present the HNB-RRF results, with the corresponding HNB-MEF results provided in the Supplementary Material.

Figure~\ref{fig:enterobacter_trajectories} illustrates the temporal dynamics and between-subject heterogeneity in the abundance of \textit{Enterobacter} through the estimated individual trajectories $\widehat{x}_i(t)$ for six subjects with different numbers of observations and proportions of zeros, together with the population trajectory $\widehat{x}_0(t)$.

\begin{figure}[htbp]
    \centering
    \includegraphics[width=0.85\textwidth]{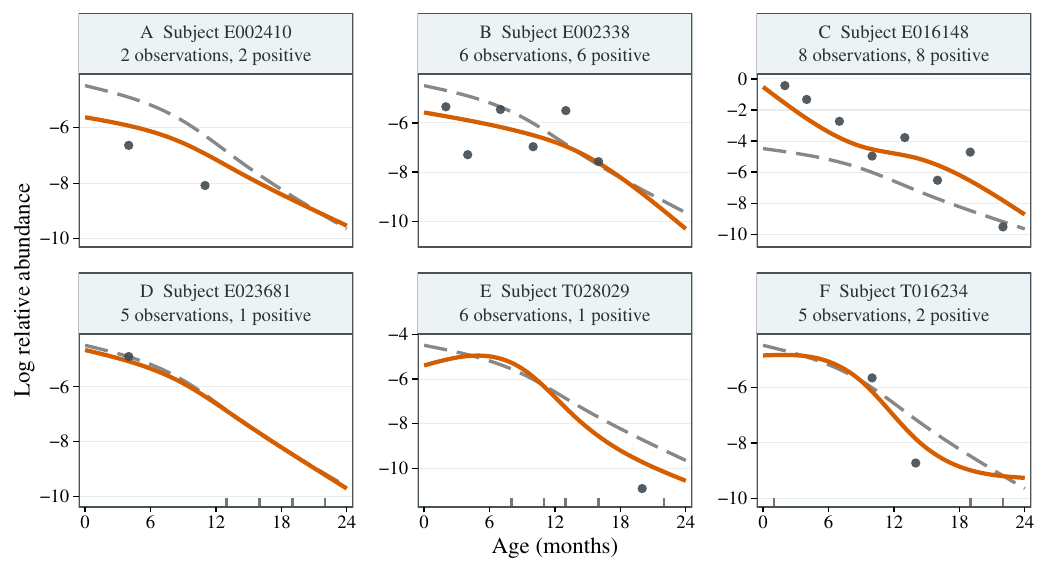}
    \caption{Estimated subject-specific log-abundance trajectories $\widehat{x}_i(t)$ of \textit{Enterobacter} for six selected subjects under HNB-RRF. Orange solid curves represent individual trajectories, and grey dashed curves represent the population trajectory $\widehat{x}_0(t)$. Points denote observed log relative abundances for positive counts, and rug marks indicate observation times with zero counts.}
    \label{fig:enterobacter_trajectories}
    \figalttext{Six panels show varying deviations of individual trajectories from the population trajectory, with no zero counts in panels A--C and frequent zero counts in panels D--F.}
\end{figure}

\begin{figure}[htbp]
    \centering
    \includegraphics[width=\textwidth]{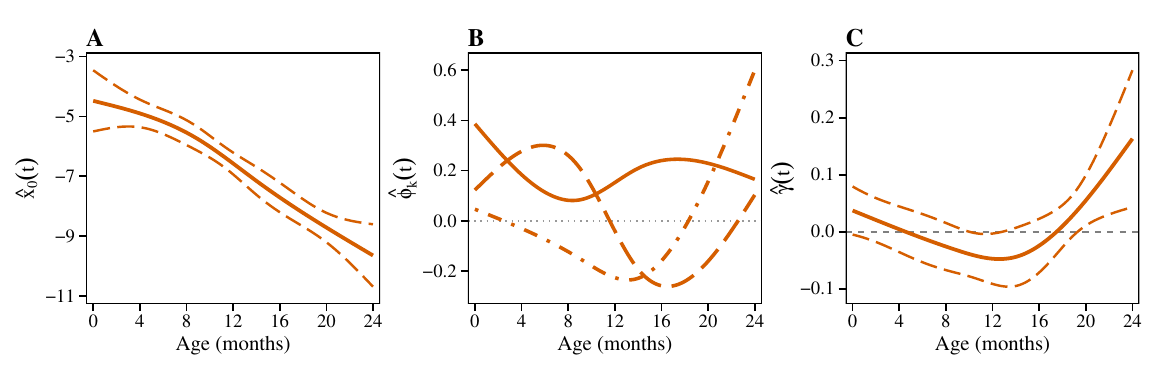}
    \caption{Estimated functional components for \textit{Enterobacter} under HNB-RRF: (A) population trajectory $\widehat{x}_0(t)$, (B) eigenfunctions $\widehat{\phi}_k(t)$ ($k=1,2,3$), and (C) time-varying coefficient function $\widehat{\gamma}(t)$. Orange long-dashed curves in panels (A) and (C) represent pointwise 95\% confidence intervals. Solid, long-dashed and dot-dashed curves in panel (B) represent the first, second and third eigenfunctions, respectively.}
    \label{fig:enterobacter_functions}
    \figalttext{The population trajectory declines over time. The three eigenfunctions exhibit distinct temporal patterns, and the estimated coefficient function is initially positive, becomes negative and subsequently returns to positive values.}
\end{figure}

Figure~\ref{fig:enterobacter_functions} presents the estimated population trajectory, eigenfunctions and time-varying coefficient function. The population trajectory in panel (A) exhibited a gradual decline in latent log-abundance over the first 24 months of life, broadly consistent with the decreasing relative abundance of Enterobacteriaceae during infancy reported by \citet{Yassour2016}.

The eigenfunctions in panel (B) characterise the main patterns of between-subject variation around the population trajectory. The three retained functional principal components accounted for 42.8\%, 32.9\% and 24.2\% of the estimated between-subject variation, respectively. The first eigenfunction was positive throughout the observation period, primarily reflecting variation in the overall abundance level. The second eigenfunction characterised a contrast between abundance at around 6 months and that at approximately 16--17 months, whereas the third reflected a contrast between the middle and the end of the observation period.

The estimated coefficient function in panel (C) was initially positive, became negative during the middle of the observation period and returned to positive values towards the end. Its temporal pattern closely resembled that of the third eigenfunction, although the corresponding principal component accounted for the smallest proportion of between-subject variation among the three retained components. This illustrates that the dominant modes of variation in microbial abundance are not necessarily those most relevant to the health outcome. The pointwise 95\% confidence intervals for $\gamma(t)$ lay entirely below zero at approximately 10--13 months and entirely above zero at approximately 19--24 months, suggesting contrasting abundance associations with milk allergy over time after accounting for microbial occurrence and the adjustment covariates. Such contrasting temporal patterns may be obscured when the coefficient function is restricted to be constant over time.

\subsection{Exploratory analysis}
\label{subsec:exploratory_analysis}

When evidence for temporal variation in abundance associations is limited, the estimated coefficient functions may nevertheless guide the construction of simpler and more interpretable association models. Following \citet{Gellar2015}, we use the HNB-RRF fit for \textit{Lactobacillus} to explore models with constant or interval-specific abundance associations.

\begin{figure}[htbp]
    \centering
    \includegraphics[width=0.675\textwidth]{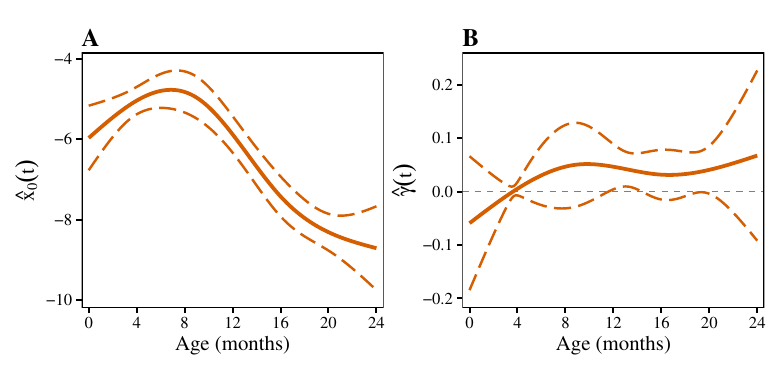}
    \caption{Estimated functional components for \textit{Lactobacillus} under HNB-RRF: (A) population trajectory $\widehat{x}_0(t)$ and (B) time-varying coefficient function $\widehat{\gamma}(t)$. Orange long-dashed curves represent pointwise 95\% confidence intervals.}
    \label{fig:lactobacillus_functions}
    \figalttext{The population trajectory peaks at around 7 months before declining. The estimated coefficient function changes from negative to positive during early infancy.}
\end{figure}

The selected spline basis dimension and the number of retained functional principal components were $q=4$ and $K=3$, respectively. As shown in Figure~\ref{fig:lactobacillus_functions}(A), the population trajectory increased during early infancy, peaked at approximately 7 months and declined thereafter. The estimated coefficient function in panel (B) was negative during approximately the first four months of life and positive thereafter. The pointwise 95\% confidence intervals for $\gamma(t)$ lay entirely above zero between approximately 12 and 14 months of age but included zero throughout the remainder of the observation period. Motivated by this pattern, we examined simpler association models based on interval averages.

For an age interval $I=[a,b]$, let $A_i(I)=(b-a)^{-1}\int_a^b X_i(t)\,dt$ denote the average subject-specific functional deviation over $I$. We consider a simplified second-stage association model of the form
\begin{equation}
    \operatorname{logit}(\eta_i)
    =
    \boldsymbol Z_i^{\top}\boldsymbol{\delta}
    +
    \beta u_i
    +
    \sum_{j=1}^{J}\omega_j A_i(I_j),
    \label{eq:window_association}
\end{equation}
where $\omega_j$ is the regression coefficient associated with $A_i(I_j)$. The model is fitted by replacing $X_i(t)$ and $u_i$ with their first-stage estimates. This formulation corresponds to a piecewise constant coefficient function $\gamma(t)=\sum_{j=1}^{J}\omega_j|I_j|^{-1}\mathbb{I}(t\in I_j)$, where $|I_j|$ denotes the length of interval $I_j$.

Setting $J=1$ and $I_1=[0,24]$ in \eqref{eq:window_association} yields a constant-coefficient model. Five additional single-interval models were fitted over 0--4, 4--12, 12--18, 18--24 and 4--24 months, respectively. Two models with $J=2$ were also considered, using intervals $[0,4]$ and $[4,24]$ in the first model and $[4,12]$ and $[18,24]$ in the second. The original functional model and a model without the abundance term were included for comparison. All models were fitted to the same subjects using the same first-stage estimates and adjustment covariates, with the occurrence term retained throughout. Model comparisons were based on the second-stage AIC.

\begin{center}
    \textbf{Put Table~\ref{tab:lactobacillus_exploratory} here}
\end{center}

As shown in Table~\ref{tab:lactobacillus_exploratory}, M7 yielded the lowest AIC, followed closely by the constant-coefficient model (M2) and M5. All three models had positive abundance coefficient estimates with nominal $p$-values below 0.05. The positive abundance association with milk allergy under M7 was broadly consistent with the higher abundance of \textit{Lactobacillus} reported in children with food sensitisation \citep{Chen2016}. Compared with the original functional model, M2, M5 and M7 achieved lower AIC values, while including two interval averages (M8 and M9) did not further reduce the AIC. These findings illustrate how the estimated coefficient function and reconstructed individual trajectories can guide the construction of parsimonious and interpretable association models.

\section{Discussion}
\label{sec:discussion}

In this study, we have proposed an RR-FPCA approach for modelling longitudinal count covariates within a two-stage framework for time-varying association analysis. To accommodate excess zeros and overdispersion in microbial abundance data, we extend the hurdle Poisson formulation to the HNB model. However, distinguishing variability attributable to the dispersion parameter from that induced by random effects can be challenging when positive-count observations are sparse. To address this issue, we use a reduced-rank representation to limit the number of covariance parameters and facilitate stable estimation of latent subject-specific trajectories.

The longitudinal gut microbiome data from the DIABIMMUNE study are presented as a motivating example to illustrate how the proposed approach characterises microbial abundance trajectories and their time-varying associations with milk allergy. Identifying developmental periods of particular relevance to allergic diseases can inform future research on age-specific prevention and intervention strategies. Moreover, when evidence for temporal variation is limited, the estimated coefficient functions can guide the construction of parsimonious association models based on average latent abundances over the entire observation period or selected age intervals, thereby improving interpretability.

The design of our simulation studies encompasses a wide range of data-generating mechanisms, including settings that reflect the characteristics of real longitudinal microbiome data. Compared with ME-FPCA, RR-FPCA offers advantages in estimation accuracy and fitting stability, particularly when longitudinal observations are sparse. The simulation results also show that the negative binomial model yields less accurate estimates of the latent trajectories and time-varying coefficient function as the proportion of zeros increases, and the hurdle Poisson model exhibits a similar deterioration as overdispersion increases. These findings highlight the importance of accounting for both features in microbiome research, vaccine studies and health behaviour research involving longitudinal count data.

The proposed methodology still has some limitations that need to be addressed. Uncertainty arising from first-stage estimation is not fully propagated into second-stage inference. Future research may explore a Bayesian joint modelling framework to account for this uncertainty in inference on time-varying associations. Furthermore, the random-intercept formulation in the occurrence component could be extended to a functional random-effects model and the association model modified accordingly to identify developmental periods during which microbial occurrence is associated with the outcome. Another interesting direction for future research is to jointly model multiple longitudinal count covariates, accounting for dependence among microbial genera to better understand the relationship between microbial community dynamics and health outcomes.


\section*{Supplementary material}


The supplementary material provides details of the Laplace approximation for the occurrence component, the ME-FPCA estimation procedure and its relationship to RR-FPCA, additional simulation studies, and supplementary results for the DIABIMMUNE data analysis.



\section*{Data availability}

The DIABIMMUNE three-country cohort data are publicly available at \url{https://diabimmune.broadinstitute.org/diabimmune/three-country-cohort}. 








\section*{Conflicts of interest}
The authors declare that they have no known competing financial interests or personal relationships that could have appeared to influence the work reported in this paper.



%
%


\bibliographystyle{oup-abbrvnat}
\bibliography{References}



\begin{sidewaystable}[htbp!]
    \centering
    \caption{Finite-sample performance of the HNB-MEF and HNB-RRF models under different sample sizes and numbers of repeated measurements per subject ($p_0=0.50$ and $\theta=5$).}
    \label{tab:sim_exp1}
    \renewcommand{\arraystretch}{1.10}
    \setlength{\tabcolsep}{3pt}
    \begin{tabular}{l@{\hspace{14pt}}r@{\hspace{8pt}}r@{\hspace{16pt}}r@{\hspace{8pt}}r@{\hspace{16pt}}r@{\hspace{8pt}}r@{\hspace{16pt}}r@{\hspace{8pt}}r}
        \toprule
        & \multicolumn{4}{c}{$n=100$}
        & \multicolumn{4}{c}{$n=200$} \\
        \cmidrule(lr){2-5}\cmidrule(lr){6-9}
        & \multicolumn{2}{c}{$m_i\in\{6,\ldots,10\}$}
        & \multicolumn{2}{c}{$m_i\in\{11,\ldots,15\}$}
        & \multicolumn{2}{c}{$m_i\in\{6,\ldots,10\}$}
        & \multicolumn{2}{c}{$m_i\in\{11,\ldots,15\}$} \\
        \cmidrule(lr){2-3}
        \cmidrule(lr){4-5}
        \cmidrule(lr){6-7}
        \cmidrule(lr){8-9}
        \textit{Parameter}
        & \multicolumn{1}{c}{\textit{Mean (SD)}}
        & \multicolumn{1}{c}{\textit{MSE}}
        & \multicolumn{1}{c}{\textit{Mean (SD)}}
        & \multicolumn{1}{c}{\textit{MSE}}
        & \multicolumn{1}{c}{\textit{Mean (SD)}}
        & \multicolumn{1}{c}{\textit{MSE}}
        & \multicolumn{1}{c}{\textit{Mean (SD)}}
        & \multicolumn{1}{c}{\textit{MSE}} \\
        \midrule

        \multicolumn{9}{l}{\textbf{HNB-MEF}} \\
        \addlinespace[0.3ex]
        $\alpha_0=0.00$ 
        & $0.0095\,(0.1306)$ & 0.0169
        & $0.0244\,(0.1168)$ & 0.0141
        & $0.0058\,(0.0878)$ & 0.0076
        & $0.0001\,(0.0870)$ & 0.0075 \\
        $\sigma_u^2=1.00$
        & $0.9400\,(0.2341)$ & 0.0575
        & $0.9906\,(0.2278)$ & 0.0513
        & $0.8900\,(0.1656)$ & 0.0391
        & $0.9601\,(0.1510)$ & 0.0241 \\
        $\theta=5.00$
        & $3.3742\,(1.3670)$ & 4.4802
        & $3.0171\,(0.9742)$ & 4.8694
        & $3.0485\,(1.1043)$ & 5.0099
        & $3.0662\,(0.8662)$ & 4.4816 \\
        $\delta_0=-1.50$
        & $-1.4053\,(0.4725)$ & 0.2284
        & $-1.3795\,(0.3818)$ & 0.1585
        & $-1.3530\,(0.3059)$ & 0.1138
        & $-1.4052\,(0.2641)$ & 0.0779 \\
        $\delta_1=1.50$
        & $1.4126\,(0.5156)$ & 0.2690
        & $1.3948\,(0.5621)$ & 0.3232
        & $1.3898\,(0.3951)$ & 0.1659
        & $1.4268\,(0.3213)$ & 0.1074 \\
        $\beta=1.25$
        & $1.2905\,(0.5199)$ & 0.2673
        & $1.2193\,(0.3601)$ & 0.1291
        & $1.2021\,(0.2926)$ & 0.0867
        & $1.1989\,(0.2843)$ & 0.0825 \\

        \addlinespace[0.8ex]
        & \multicolumn{2}{r}{\textit{MISE}}
        & \multicolumn{2}{r}{\textit{MISE}}
        & \multicolumn{2}{r}{\textit{MISE}}
        & \multicolumn{2}{r}{\textit{MISE}} \\
        $x_0(\cdot)$
        & \multicolumn{2}{r}{0.0334}
        & \multicolumn{2}{r}{0.0294}
        & \multicolumn{2}{r}{0.0229}
        & \multicolumn{2}{r}{0.0220} \\
        $X_i(\cdot)$
        & \multicolumn{2}{r}{0.7515}
        & \multicolumn{2}{r}{0.5651}
        & \multicolumn{2}{r}{0.6997}
        & \multicolumn{2}{r}{0.5318} \\
        $C(\cdot,\cdot)$
        & \multicolumn{2}{r}{0.3899}
        & \multicolumn{2}{r}{0.3327}
        & \multicolumn{2}{r}{0.2802}
        & \multicolumn{2}{r}{0.2560} \\
        $\gamma(\cdot)$
        & \multicolumn{2}{r}{2.2090}
        & \multicolumn{2}{r}{0.4728}
        & \multicolumn{2}{r}{0.4869}
        & \multicolumn{2}{r}{0.4803} \\
        Fitting success
        & \multicolumn{2}{r}{59\%}
        & \multicolumn{2}{r}{82\%}
        & \multicolumn{2}{r}{68\%}
        & \multicolumn{2}{r}{89\%} \\

        \addlinespace[1.5ex]
        \multicolumn{9}{l}{\textbf{HNB-RRF}} \\
        \addlinespace[0.3ex]
        $\alpha_0=0.00$
        & $0.0148\,(0.1276)$ & 0.0163
        & $0.0073\,(0.1218)$ & 0.0147
        & $0.0013\,(0.0882)$ & 0.0077
        & $0.0015\,(0.0856)$ & 0.0073 \\
        $\sigma_u^2=1.00$
        & $0.8912\,(0.2396)$ & 0.0687
        & $0.9848\,(0.2211)$ & 0.0486
        & $0.8950\,(0.1633)$ & 0.0374
        & $0.9627\,(0.1505)$ & 0.0238 \\
        $\theta=5.00$
        & $5.8134\,(1.3484)$ & 2.4616
        & $5.0263\,(0.8808)$ & 0.7687
        & $5.1903\,(0.8962)$ & 0.8314
        & $4.8880\,(0.5342)$ & 0.2951 \\
        $\delta_0=-1.50$
        & $-1.4346\,(0.5567)$ & 0.3111
        & $-1.3787\,(0.3875)$ & 0.1634
        & $-1.3609\,(0.3086)$ & 0.1136
        & $-1.4063\,(0.2908)$ & 0.0925 \\
        $\delta_1=1.50$
        & $1.4565\,(0.6278)$ & 0.3921
        & $1.3952\,(0.5418)$ & 0.3016
        & $1.4129\,(0.3734)$ & 0.1456
        & $1.4516\,(0.3446)$ & 0.1199 \\
        $\beta=1.25$
        & $1.3118\,(0.5597)$ & 0.3139
        & $1.2116\,(0.3700)$ & 0.1370
        & $1.2263\,(0.2704)$ & 0.0729
        & $1.2037\,(0.2863)$ & 0.0833 \\

        \addlinespace[0.8ex]
        & \multicolumn{2}{r}{\textit{MISE}}
        & \multicolumn{2}{r}{\textit{MISE}}
        & \multicolumn{2}{r}{\textit{MISE}}
        & \multicolumn{2}{r}{\textit{MISE}} \\
        $x_0(\cdot)$
        & \multicolumn{2}{r}{0.0383}
        & \multicolumn{2}{r}{0.0235}
        & \multicolumn{2}{r}{0.0179}
        & \multicolumn{2}{r}{0.0140} \\
        $X_i(\cdot)$
        & \multicolumn{2}{r}{0.5683}
        & \multicolumn{2}{r}{0.3588}
        & \multicolumn{2}{r}{0.5215}
        & \multicolumn{2}{r}{0.3336} \\
        $C(\cdot,\cdot)$
        & \multicolumn{2}{r}{0.1238}
        & \multicolumn{2}{r}{0.0800}
        & \multicolumn{2}{r}{0.0574}
        & \multicolumn{2}{r}{0.0376} \\
        $\gamma(\cdot)$
        & \multicolumn{2}{r}{0.8010}
        & \multicolumn{2}{r}{0.3241}
        & \multicolumn{2}{r}{0.1529}
        & \multicolumn{2}{r}{0.1528} \\
        Fitting success
        & \multicolumn{2}{r}{100\%}
        & \multicolumn{2}{r}{100\%}
        & \multicolumn{2}{r}{100\%}
        & \multicolumn{2}{r}{100\%} \\
        \bottomrule
    \end{tabular}

    \vspace{0.7ex}
    \begin{minipage}{0.90\textheight}
        \footnotesize
        \textit{Note:} Mean, SD, MSE, and MISE were calculated across successful Monte Carlo replications. Fitting success denotes the proportion of all 100 Monte Carlo replications yielding a successful final fit.
    \end{minipage}
\end{sidewaystable}

\begin{sidewaystable}[p]
    \centering
    \caption{Finite-sample performance of HNB-RRF and NB-RRF under varying proportions of zeros (a), and of HNB-RRF and HP-RRF under varying levels of overdispersion (b), for $n=200$ and $m_i\sim\operatorname{DU}\{6,\ldots,10\}$.}
    \label{tab:sim_exp2}

    \footnotesize
    \renewcommand{\arraystretch}{1.05}
    \setlength{\tabcolsep}{2pt}

    \resizebox{0.95\textheight}{!}{%
    \begin{tabular}{
        l@{\hspace{6pt}}
        r@{\hspace{3pt}}r@{\hspace{5pt}}
        r@{\hspace{3pt}}r@{\hspace{8pt}}
        r@{\hspace{3pt}}r@{\hspace{5pt}}
        r@{\hspace{3pt}}r@{\hspace{8pt}}
        r@{\hspace{3pt}}r@{\hspace{5pt}}
        r@{\hspace{3pt}}r}
        \toprule

        \multicolumn{13}{l}{\textbf{(a) Proportions of zeros ($\theta=5$)}} \\
        \addlinespace[3pt]

        & \multicolumn{4}{c}{$p_0=0.30$}
        & \multicolumn{4}{c}{$p_0=0.50$}
        & \multicolumn{4}{c}{$p_0=0.70$} \\
        \cmidrule(lr){2-5}
        \cmidrule(lr){6-9}
        \cmidrule(lr){10-13}

        & \multicolumn{2}{c}{HNB-RRF}
        & \multicolumn{2}{c}{NB-RRF}
        & \multicolumn{2}{c}{HNB-RRF}
        & \multicolumn{2}{c}{NB-RRF}
        & \multicolumn{2}{c}{HNB-RRF}
        & \multicolumn{2}{c}{NB-RRF} \\
        \cmidrule(lr){2-3}
        \cmidrule(lr){4-5}
        \cmidrule(lr){6-7}
        \cmidrule(lr){8-9}
        \cmidrule(lr){10-11}
        \cmidrule(lr){12-13}

        \textit{Parameter}
        & \multicolumn{1}{c}{\textit{Mean (SD)}} & \multicolumn{1}{c}{\textit{MSE}}
        & \multicolumn{1}{c}{\textit{Mean (SD)}} & \multicolumn{1}{c}{\textit{MSE}}
        & \multicolumn{1}{c}{\textit{Mean (SD)}} & \multicolumn{1}{c}{\textit{MSE}}
        & \multicolumn{1}{c}{\textit{Mean (SD)}} & \multicolumn{1}{c}{\textit{MSE}}
        & \multicolumn{1}{c}{\textit{Mean (SD)}} & \multicolumn{1}{c}{\textit{MSE}}
        & \multicolumn{1}{c}{\textit{Mean (SD)}} & \multicolumn{1}{c}{\textit{MSE}} \\
        \midrule

        $\alpha_0$
        & $1.0020\,(0.0893)$ & 0.0079
        & --- & ---
        & $0.0011\,(0.0857)$ & 0.0073
        & --- & ---
        & $-1.0041\,(0.0707)$ & 0.0050
        & --- & --- \\

        $\sigma_u^2=1.00$
        & $0.9354\,(0.1777)$ & 0.0354
        & --- & ---
        & $0.9245\,(0.1717)$ & 0.0349
        & --- & ---
        & $0.9272\,(0.2124)$ & 0.0500
        & --- & --- \\

        $\theta=5.00$
        & $5.0742\,(0.5916)$ & 0.3520
        & $0.7862\,(0.0783)$ & ---
        & $5.3391\,(0.9063)$ & 0.9281
        & $0.3521\,(0.0380)$ & ---
        & $6.3213\,(2.5623)$ & 8.2453
        & $0.1541\,(0.0172)$ & --- \\

        $\delta_0=-1.50$
        & $-1.2918\,(0.3013)$ & 0.1332
        & $-1.1543\,(0.2559)$ & 0.1843
        & $-1.3434\,(0.3075)$ & 0.1181
        & $-1.1176\,(0.2554)$ & 0.2108
        & $-1.3406\,(0.2818)$ & 0.1040
        & $-1.0966\,(0.2520)$ & 0.2256 \\

        $\delta_1=1.50$
        & $1.3282\,(0.3940)$ & 0.1832
        & $1.1439\,(0.3461)$ & 0.2454
        & $1.3449\,(0.3968)$ & 0.1799
        & $1.1440\,(0.3499)$ & 0.2479
        & $1.3118\,(0.3579)$ & 0.1622
        & $1.1630\,(0.3382)$ & 0.2268 \\

        $\beta=1.25$
        & $1.2006\,(0.3356)$ & 0.1140
        & --- & ---
        & $1.2276\,(0.3269)$ & 0.1063
        & --- & ---
        & $1.1874\,(0.2975)$ & 0.0915
        & --- & --- \\

        \addlinespace[4pt]

        & \multicolumn{2}{c}{\textit{MISE}}
        & \multicolumn{2}{c}{\textit{MISE}}
        & \multicolumn{2}{c}{\textit{MISE}}
        & \multicolumn{2}{c}{\textit{MISE}}
        & \multicolumn{2}{c}{\textit{MISE}}
        & \multicolumn{2}{c}{\textit{MISE}} \\

        $x_0(\cdot)$
        & \multicolumn{2}{c}{0.0131}
        & \multicolumn{2}{c}{0.0447}
        & \multicolumn{2}{c}{0.0164}
        & \multicolumn{2}{c}{0.2761}
        & \multicolumn{2}{c}{0.0269}
        & \multicolumn{2}{c}{1.0823} \\

        $X_i(\cdot)$
        & \multicolumn{2}{c}{0.3415}
        & \multicolumn{2}{c}{0.7035}
        & \multicolumn{2}{c}{0.5193}
        & \multicolumn{2}{c}{1.0744}
        & \multicolumn{2}{c}{0.8138}
        & \multicolumn{2}{c}{1.4866} \\

        $C(\cdot,\cdot)$
        & \multicolumn{2}{c}{0.0457}
        & \multicolumn{2}{c}{0.2036}
        & \multicolumn{2}{c}{0.0647}
        & \multicolumn{2}{c}{0.3564}
        & \multicolumn{2}{c}{0.1094}
        & \multicolumn{2}{c}{0.9330} \\

        $\gamma(\cdot)$
        & \multicolumn{2}{c}{0.1168}
        & \multicolumn{2}{c}{3.3737}
        & \multicolumn{2}{c}{0.2422}
        & \multicolumn{2}{c}{6.1196}
        & \multicolumn{2}{c}{0.5520}
        & \multicolumn{2}{c}{14.8073} \\

        \addlinespace[3pt]

        Fitting success
        & \multicolumn{2}{c}{100\%}
        & \multicolumn{2}{c}{100\%}
        & \multicolumn{2}{c}{100\%}
        & \multicolumn{2}{c}{100\%}
        & \multicolumn{2}{c}{100\%}
        & \multicolumn{2}{c}{100\%} \\

        \addlinespace[8pt]

        \multicolumn{13}{l}{\textbf{(b) Overdispersion levels ($p_0=0.50$)}} \\
        \addlinespace[3pt]

        & \multicolumn{4}{c}{$\theta=2$}
        & \multicolumn{4}{c}{$\theta=5$}
        & \multicolumn{4}{c}{$\theta=10$} \\
        \cmidrule(lr){2-5}
        \cmidrule(lr){6-9}
        \cmidrule(lr){10-13}

        & \multicolumn{2}{c}{HNB-RRF}
        & \multicolumn{2}{c}{HP-RRF}
        & \multicolumn{2}{c}{HNB-RRF}
        & \multicolumn{2}{c}{HP-RRF}
        & \multicolumn{2}{c}{HNB-RRF}
        & \multicolumn{2}{c}{HP-RRF} \\
        \cmidrule(lr){2-3}
        \cmidrule(lr){4-5}
        \cmidrule(lr){6-7}
        \cmidrule(lr){8-9}
        \cmidrule(lr){10-11}
        \cmidrule(lr){12-13}

        \textit{Parameter}
        & \multicolumn{1}{c}{\textit{Mean (SD)}} & \multicolumn{1}{c}{\textit{MSE}}
        & \multicolumn{1}{c}{\textit{Mean (SD)}} & \multicolumn{1}{c}{\textit{MSE}}
        & \multicolumn{1}{c}{\textit{Mean (SD)}} & \multicolumn{1}{c}{\textit{MSE}}
        & \multicolumn{1}{c}{\textit{Mean (SD)}} & \multicolumn{1}{c}{\textit{MSE}}
        & \multicolumn{1}{c}{\textit{Mean (SD)}} & \multicolumn{1}{c}{\textit{MSE}}
        & \multicolumn{1}{c}{\textit{Mean (SD)}} & \multicolumn{1}{c}{\textit{MSE}} \\
        \midrule

        $\alpha_0=0.00$
        & $0.0011\,(0.0857)$ & 0.0073
        & $0.0011\,(0.0857)$ & 0.0073
        & $0.0011\,(0.0857)$ & 0.0073
        & $0.0011\,(0.0857)$ & 0.0073
        & $0.0011\,(0.0857)$ & 0.0073
        & $0.0011\,(0.0857)$ & 0.0073 \\

        $\sigma_u^2=1.00$
        & $0.9245\,(0.1717)$ & 0.0349
        & $0.9245\,(0.1717)$ & 0.0349
        & $0.9245\,(0.1717)$ & 0.0349
        & $0.9245\,(0.1717)$ & 0.0349
        & $0.9245\,(0.1717)$ & 0.0349
        & $0.9245\,(0.1717)$ & 0.0349 \\

        $\theta$
        & $2.1730\,(0.3816)$ & 0.1741
        & --- & ---
        & $5.3391\,(0.9063)$ & 0.9281
        & --- & ---
        & $10.6095\,(3.1114)$ & 9.9552
        & --- & --- \\

        $\delta_0=-1.50$
        & $-1.3451\,(0.3046)$ & 0.1159
        & $-1.3076\,(0.3019)$ & 0.1272
        & $-1.3434\,(0.3075)$ & 0.1181
        & $-1.3220\,(0.3019)$ & 0.1219
        & $-1.3332\,(0.3054)$ & 0.1202
        & $-1.3239\,(0.3046)$ & 0.1229 \\

        $\delta_1=1.50$
        & $1.3247\,(0.3910)$ & 0.1821
        & $1.3221\,(0.3906)$ & 0.1827
        & $1.3449\,(0.3968)$ & 0.1799
        & $1.3401\,(0.3936)$ & 0.1790
        & $1.3374\,(0.4019)$ & 0.1863
        & $1.3361\,(0.4009)$ & 0.1860 \\

        $\beta=1.25$
        & $1.2066\,(0.3143)$ & 0.0997
        & $1.2098\,(0.3129)$ & 0.0986
        & $1.2276\,(0.3269)$ & 0.1063
        & $1.2333\,(0.3280)$ & 0.1068
        & $1.2225\,(0.3306)$ & 0.1089
        & $1.2211\,(0.3294)$ & 0.1083 \\

        \addlinespace[4pt]

        & \multicolumn{2}{c}{\textit{MISE}}
        & \multicolumn{2}{c}{\textit{MISE}}
        & \multicolumn{2}{c}{\textit{MISE}}
        & \multicolumn{2}{c}{\textit{MISE}}
        & \multicolumn{2}{c}{\textit{MISE}}
        & \multicolumn{2}{c}{\textit{MISE}} \\

        $x_0(\cdot)$
        & \multicolumn{2}{c}{0.0192}
        & \multicolumn{2}{c}{0.0336}
        & \multicolumn{2}{c}{0.0164}
        & \multicolumn{2}{c}{0.0200}
        & \multicolumn{2}{c}{0.0152}
        & \multicolumn{2}{c}{0.0166} \\

        $X_i(\cdot)$
        & \multicolumn{2}{c}{0.6435}
        & \multicolumn{2}{c}{0.9597}
        & \multicolumn{2}{c}{0.5193}
        & \multicolumn{2}{c}{0.6135}
        & \multicolumn{2}{c}{0.4733}
        & \multicolumn{2}{c}{0.5015} \\

        $C(\cdot,\cdot)$
        & \multicolumn{2}{c}{0.0800}
        & \multicolumn{2}{c}{0.2902}
        & \multicolumn{2}{c}{0.0647}
        & \multicolumn{2}{c}{0.1082}
        & \multicolumn{2}{c}{0.0539}
        & \multicolumn{2}{c}{0.0676} \\

        $\gamma(\cdot)$
        & \multicolumn{2}{c}{0.3922}
        & \multicolumn{2}{c}{0.4390}
        & \multicolumn{2}{c}{0.2422}
        & \multicolumn{2}{c}{0.8061}
        & \multicolumn{2}{c}{0.2190}
        & \multicolumn{2}{c}{0.3744} \\

        \addlinespace[3pt]

        Fitting success
        & \multicolumn{2}{c}{100\%}
        & \multicolumn{2}{c}{100\%}
        & \multicolumn{2}{c}{100\%}
        & \multicolumn{2}{c}{100\%}
        & \multicolumn{2}{c}{100\%}
        & \multicolumn{2}{c}{100\%} \\

        \bottomrule
    \end{tabular}%
    }

    \par\vspace{0.7ex}

    \begin{minipage}{0.95\textheight}
        \footnotesize
        \textit{Note:} SD, MSE and MISE denote standard deviation, mean squared error and mean integrated squared error, respectively. All estimation summaries are based on successful Monte Carlo replications. Fitting success denotes the proportion of successful fits among 100 replications. An em dash indicates that the corresponding parameter or performance measure is not applicable or not reported. The MSE of $\theta$ is not reported for NB-RRF because its dispersion parameter is not directly comparable with that of HNB-RRF.
    \end{minipage}
\end{sidewaystable}

\begin{table}[htbp]
    \centering
    \caption{Occurrence associations with milk allergy in the DIABIMMUNE study.}
    \label{tab:diabimmune_occurrence}
    \renewcommand{\arraystretch}{1.10}
    \setlength{\tabcolsep}{5pt}
    \begin{tabular}{lrrrrrr}
        \toprule
        & \multicolumn{3}{c}{HNB-MEF}
        & \multicolumn{3}{c}{HNB-RRF} \\
        \cmidrule(lr){2-4}
        \cmidrule(lr){5-7}
        Genus
        & $\widehat{\beta}$ & $p$-value & Adj. $p$
        & $\widehat{\beta}$ & $p$-value & Adj. $p$ \\
        \midrule
        \textit{Bulleidia}
        & -1.089 & 0.0040 & \textbf{0.0456}
        & -1.089 & 0.0040 & \textbf{0.0957} \\
        \textit{Prevotella}
        & -0.976 & 0.0039 & \textbf{0.0456}
        & -0.981 & 0.0042 & \textbf{0.0957} \\
        \textit{Actinobacillus}
        & -0.745 & 0.0164 & 0.1260
        & -0.752 & 0.0161 & 0.2465 \\
        \textit{Corynebacterium}
        & --- & --- & ---
        & -1.222 & 0.0381 & 0.4379 \\
        \bottomrule
    \end{tabular}

    \vspace{1mm}
    \begin{minipage}{0.98\linewidth}
        \footnotesize
        \textit{Note:} Genera with an unadjusted $p$-value below 0.05 under either model are reported. The Benjamini--Hochberg procedure was applied separately across the 23 genera successfully fitted by HNB-MEF and the 46 genera successfully fitted by HNB-RRF. Bold values indicate significance at an FDR level of 10\%. Em dashes indicate fitting failure.
    \end{minipage}
\end{table}

\begin{table}[h]
    \centering
    \caption{Comparison of candidate second-stage association models for \textit{Lactobacillus} under HNB-RRF.}
    \label{tab:lactobacillus_exploratory}
    \renewcommand{\arraystretch}{1.10}
    \setlength{\tabcolsep}{8pt}
    \begin{tabular}{llrrr}
        \toprule
        Model & Abundance effect
        & Estimate (SE) & $p$-value & AIC \\
        \midrule
        M0 & None
        & --- & --- & 218.553 \\
        M1 & Functional
        & --- & --- & 217.384 \\
        M2 & 0--24 months
        & 0.848 (0.339) & 0.0122 & 213.839 \\
        M3 & 0--4 months
        & 0.234 (0.605) & 0.6986 & 220.404 \\
        M4 & 4--12 months
        & 0.262 (0.183) & 0.1516 & 218.392 \\
        M5 & 12--18 months
        & 0.345 (0.147) & 0.0191 & 214.766 \\
        M6 & 18--24 months
        & 0.091 (0.159) & 0.5653 & 220.223 \\
        M7 & 4--24 months
        & 0.743 (0.292) & 0.0110 & \textbf{213.604} \\
        M8 & 0--4 months
        & $-0.282$ (0.662) & 0.6702 & 215.420 \\
           & 4--24 months
        & 0.784 (0.308) & 0.0111 & \\
        M9 & 4--12 months
        & 0.633 (0.258) & 0.0139 & 215.630 \\
           & 18--24 months
        & 0.486 (0.227) & 0.0321 & \\
        \bottomrule
    \end{tabular}

    \vspace{1mm}
    \begin{minipage}{0.98\linewidth}
        \footnotesize
        \textit{Note:} Estimates and standard errors correspond to the coefficients $\omega_j$ in \eqref{eq:window_association}. The reported standard errors and nominal Wald $p$-values do not account for uncertainty arising from data-driven interval selection or first-stage estimation. Em dashes indicate that a scalar abundance coefficient is not applicable. The lowest AIC is highlighted in bold.
    \end{minipage}
\end{table}


%


%
%
%

\end{document}